\documentclass[aps, twocolumn, prl]{revtex4-2}
\usepackage[utf8]{inputenc}
\usepackage{amsfonts, amssymb, braket, mathtools}
\usepackage[caption=false]{subfig}
\usepackage[export]{adjustbox}
\usepackage[colorlinks=true, linkcolor=red , citecolor=blue]{hyperref}
\usepackage[capitalise]{cleveref}
\usepackage{graphicx}
\usepackage[inline, shortlabels]{enumitem}
\usepackage{bbm}
\usepackage{bbold}
\usepackage{float}
\usepackage{array}
\usepackage[T1]{fontenc}
\usepackage{chngcntr}
\usepackage[normalem]{ulem}
\usepackage{color}
\usepackage{adjustbox}
\usepackage{multirow}
\usepackage{xfp}
\usepackage{siunitx}
\usepackage{booktabs}

\begin{document}

%------------------------------------------------------------------------------------------------
\title{Reconfigurable four-photon entanglement from a telecom C-band quantum dot}

\author{Nico Hauser$^{1,2,*}$, Sebastian Mayer$^{1,2}$, Yorick Reum$^3$, Tobias Huber-Loyola$^{2,4}$, Andreas T. Pfenning$^3$, Sven H\"ofling$^{3}$, and Stefanie Barz$^{1,2}$}

\affiliation{$^1$Institute for Functional Matter and Quantum Technologies, University of Stuttgart, 70569 Stuttgart, Germany\\
$^2$Centre for Integrated Quantum Science and Technology (IQST), University of Stuttgart, 70569 Stuttgart, Germany \\
$^3$Julius-Maximilians-Universit\"at W\"urzburg, Physikalisches Institut and Würzburg-Dresden Cluster of Excellence ctd.qmat, Am Hubland, 97074 Würzburg, Bavaria, Germany\\
$^4$Institute of Photonics and Quantum Electronics (IPQ), Karlsruhe Institute of Technology (KIT), 76131 Karlsruhe, Germany\\
$^*$nico.hauser@qit.uni-stuttgart.de}

%------------------------------------------------------------------------------------------------
\begin{abstract}
Quantum dots emitting directly in the telecom C-band are a prime photon source for photonic quantum technologies. While the generation of indistinguishable single photons from such devices has been demonstrated, the generation of multi-photon entangled states remains challenging.
Here, we use actively demultiplexed single photons from a telecom C-band quantum dot and a fibre-integrated 4×4 multiport splitter to generate postselected four-photon entanglement. By adjusting only single-photon input polarisations, the same setup generates four-photon GHZ and W states and heralded two-photon Bell states. We achieve fidelities of 0.947$\pm$0.009 to the GHZ state, 0.837$\pm$0.010 to the W state, and 0.94$\pm$0.04 and 0.96$\pm$0.03 to the heralded Bell states. To our knowledge, this is the first generation of genuine four-photon entanglement from a quantum dot emitting directly in the telecom C-band, reaching fidelities previously only achieved with probabilistic photon sources. This paves the way for near-term multi-party quantum technologies in existing fibre networks.

\end{abstract}

%------------------------------------------------------------------------------------------------
\maketitle

%------------------------------------------------------------------------------------------------

%_______________________________________________________________________________________

%SETUP FIGURE
\begin{figure*}[tb]
	\centering
	\includegraphics[width=1\linewidth]{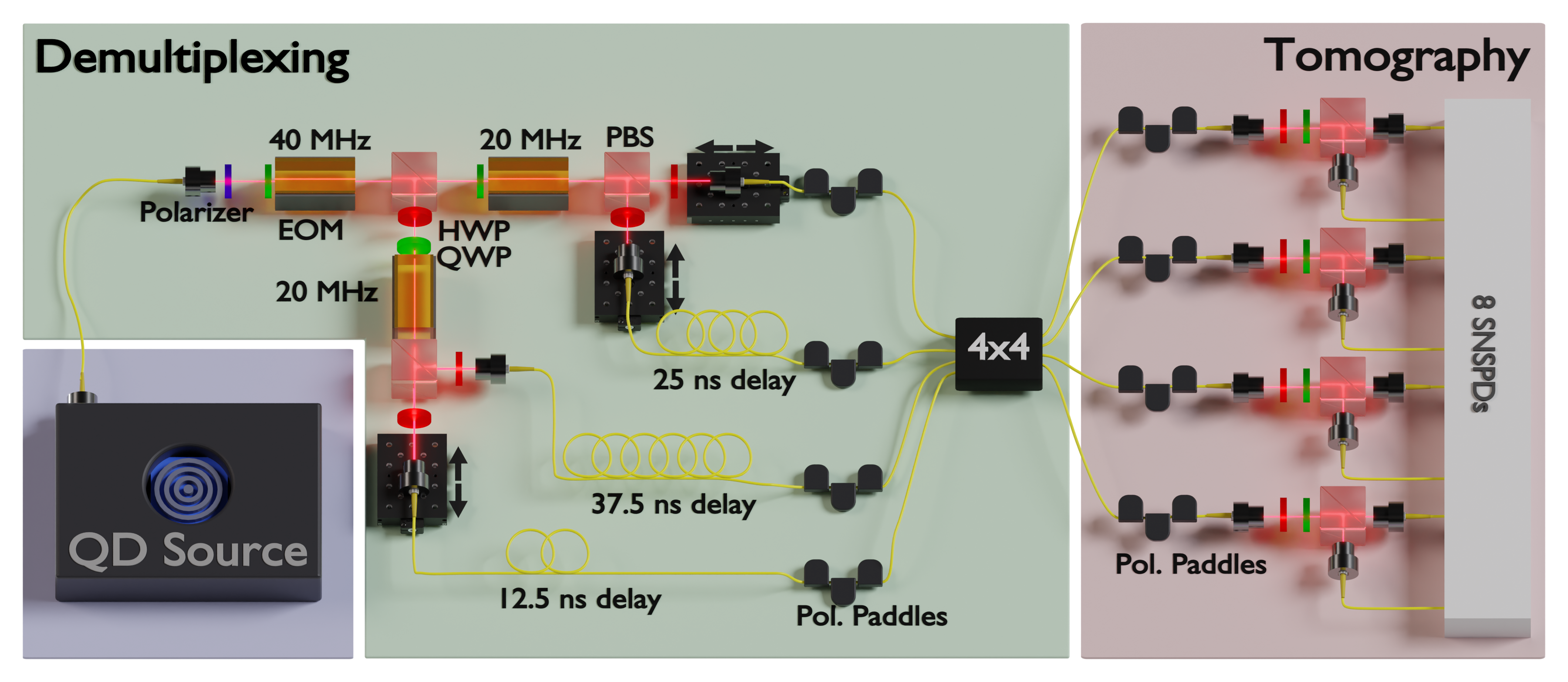}
	\caption{\textbf{Experimental setup for generating reconfigurable entangled multi-photon states.} 
    Indistinguishable single photons are generated using a telecom quantum dot (QD) in a circular Bragg grating (CBG) resonator. Up to four consecutively emitted single photons are then spatially separated using resonantly driven electro-optic modulators (EOMs), phase-locked to the QD excitation laser (\SI{80}{MHz} repetition rate). The individual photons in the output are then prepared in the desired input polarisation using half-wave plates (HWPs) and delayed through single-mode fibres to guarantee temporal indistinguishability at the fibre-integrated 4×4 multiport splitter. Fibre polarisation paddles ensure that the input polarisation is preserved throughout the setup. The output state after the splitter is analysed using a four-mode tomography stage with eight superconducting nanowire single-photon detectors (SNSPDs).}
	\label{fig:setup}
\end{figure*}

%--------------------------------------------------------------------

%_______________________________________________________________________________________

\section{Introduction} 
Generating high-fidelity multi-photon entangled states is a key challenge towards the implementation of quantum communication and quantum computation protocols~\cite{pan2012, Kimble2008,Wehner2018}. To be compatible with the existing fibre infrastructure for communication protocols as well as silicon-based integrated photonic chips for computation protocols, these entangled states should be generated at telecom wavelengths, ideally in the C-band around \SI{1550}{nm}, where transmission losses through optical fibre are lowest~\cite{Silverstone2016, Vajner2022, PsiQuantum_team2025}. Greenberger-Horne-Zeilinger (GHZ) states are of particular interest for advanced photonic quantum technologies, enabling quantum conference key agreement~\cite{Proietti2021, Pickston2023, murta2020}, secret sharing~\cite{Hillery1999, Pont2024}, anonymous multi-partite communication~\cite{Webb24, ruckle2023, Thalacker2021}, distributed quantum sensing~\cite{Ho2026} or even quantum voting protocols~\cite{Marcellino2026, LaurentPuig2026}. Therefore, the generation of high-fidelity GHZ states in the C-band is a stepping stone towards the near-term adoption of quantum photonic protocols in existing fibre networks.

So far, the generation of these entangled states in the telecom C-band has mostly relied on inherently probabilistic photon sources based on spontaneous parametric down-conversion (SPDC)~\cite{Tsujimoto2018, Proietti2021, Pickston2023, Webb24, dosSantosMartins2025, Marcellino2026, Kumar_2023}. While these sources generate highly indistinguishable heralded single photons as well as entangled photon states, their scalability is inherently limited due to higher-order pair emissions, which create a trade-off between brightness and quality of the generated states~\cite{pan2012, wang2016}.

As deterministic photon sources, quantum dots (QDs) avoid this trade-off. For near-infrared wavelengths, they have been shown to be excellent sources of single photons with high brightness and indistinguishability~\cite{Somaschi2016, Ding2016, Tomm2021} as well as sources of entangled photons~\cite{Akopian2006,wang2019,Huber2018, Schwartz2016, Cogan2023, liu2019, Istrati2020, Li2020, Pont2024, Cao2024, Maring2024}. While near-infrared quantum-dot photons can be brought to the C-band by quantum frequency conversion~\cite{Zaske2012, DeGreve2012, Morrison2021, chen2024, cohen2026}, the conversion adds loss and can introduce additional pump-induced noise~\cite{Strassmann19}.

In recent years, there has been considerable progress in bringing these properties into the telecom regime by using QDs that emit directly in the telecom C-band, offering high count rates and indistinguishability~\cite{Nawrath2021,nawrath2023, Anderson2020, Kaupp_CBand_emitter, Holewa2024, kim2025twophotoninterferenceinasquantum, Hauser2026}. Entanglement generation with these devices has been demonstrated using the biexciton-exciton cascade for two-photon entanglement generation~\cite{Muller2018, zeuner2021, Lettner2021, musial2025, joos2026_entanglement, joos2026} and, more recently, using spin-photon entanglement~\cite{Laccotripes2024_ncom,laccotripes2025, peniakov2026}. Spin-based schemes can offer a scalable, deterministic platform for multi-photon entanglement generation but require long spin-coherence times, precise spin control and short excited-state lifetimes~\cite{Michl2026}.

Here, we present a complementary approach to the generation of multi-photon entangled states from telecom QDs, which requires only indistinguishable single photons in the inputs of a 4×4 multiport splitter and postselection on one photon per output~\cite{Beige2005, Bhatti_2025, Kumar_2023}. Using actively demultiplexed photons from a telecom QD, we demonstrate the generation of four-photon GHZ states and report a fidelity of 0.947$\pm$0.009, approaching state-of-the-art SPDC-based experiments~\cite{Zhang2016, Webb24, dosSantosMartins2025} and exceeding near-infrared QDs~\cite{Pont2024}. We show that the same setup can be reconfigured to generate four-photon W states and heralded two-photon Bell states by changing only the polarisation of the single-photon inputs.
Our results demonstrate that quantum-dot-based photon sources can generate multi-photon entangled states with fidelities approaching those of their probabilistic counterparts, establishing them as a promising platform for near-term applications of photonic quantum technologies, deployable in real-world fibre networks.

\begin{figure*}
    \centering
    \includegraphics[width=1\linewidth]{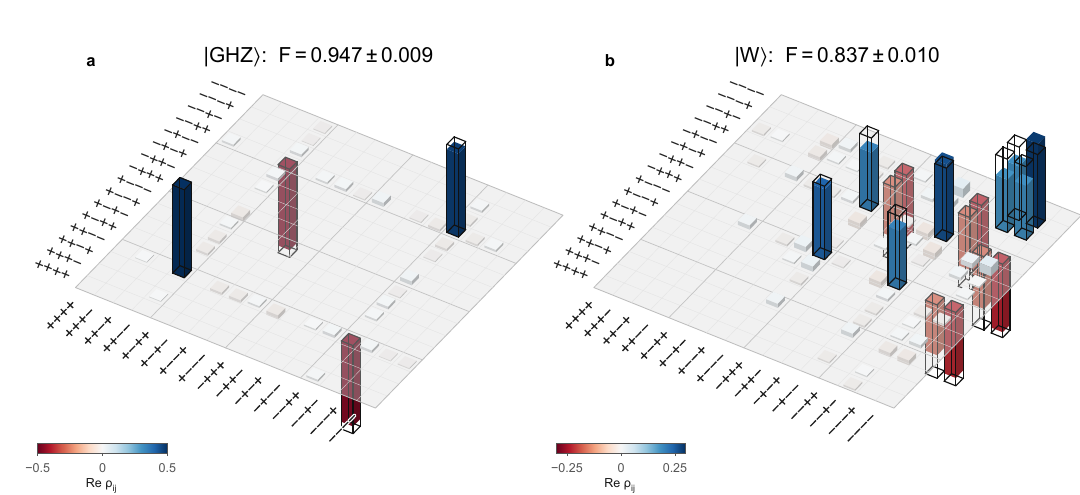}
    \caption{\textbf{Reconstructed density matrix for the four-photon GHZ and W states.} Real part of the reconstructed density matrix for the generated a) GHZ state and b) W state in the X-basis. Positive values are denoted in blue and negative values in red. Black boxes show the density matrix of the ideal GHZ and W state, respectively. From the density matrices we determine a fidelity of $F_\text{GHZ}=0.947\pm0.009$ and a purity of $P_\text{GHZ}=0.911\pm0.017$ for the GHZ state and $F_\text{W}=0.837\pm0.010$ and $P_\text{W}=0.738\pm0.016$ for the W state. Full density matrices with numerical values are listed in Supplementary Information B.}
    \label{fig:ghz_W_results}
\end{figure*}

\section{Experiment}\label{sec:exp}

The single-photon source used in this experiment is an InAs/InAlGaAs QD in a circular Bragg grating (CBG) resonator emitting highly indistinguishable single photons in the telecom C-band~\cite{kim2025twophotoninterferenceinasquantum, Hauser2026}. We measure a two-photon indistinguishability of $V_\text{HOM}=0.910\pm0.010$ (see Supplementary Information A for more details on the QD setup and excitation). For detailed information on the growth, design and nanofabrication, see~\cite{kim2025twophotoninterferenceinasquantum}.

The generated single photons are sent to an active demultiplexing setup. Here, resonantly driven electro-optic modulators (EOMs) are phase-locked to the excitation laser (\SI{80}{MHz} repetition rate) and modulate the polarisation state of consecutively emitted single photons~\cite{Muenzberg2022}. Four photons are deterministically sorted into four spatially separated output modes, where their polarisation state is set using half-wave plates (HWPs). Their temporal indistinguishability at the 4×4 multiport splitter is set using fibre delay lines.

The 4×4 multiport splitter implements a discrete Fourier transform matrix of the form~\cite{Beige2005}
\begin{equation}
\hat{U}_{4\times4} = \frac{1}{2}
\begin{pmatrix}
1 & 1 & 1 & 1 \\
1 & 1 & -1 & -1 \\
1 & -1 & i & -i \\
1 & -1 & -i & i
\end{pmatrix},
\end{equation}
up to relabelling of input and output modes.
After the 4×4 multiport splitter, the photons are sent to a tomography stage, where all 81 combinations of X-, Y- and Z-basis measurements can be performed to analyse the generated quantum state.

By choosing the polarisation of the photons in each output of the demultiplexer and postselecting on one photon per output, we generate four-photon GHZ and W states along with heralded two-photon Bell states~\cite{Beige2005, Bhatti_2025}.

For all measurements, a coincidence window of \SI{1}{ns} was chosen. Analysis is done on raw data without any background correction.

\section{RESULTS} 

\subsection{Four-photon GHZ state}

The single-photon inputs to the 4×4 multiport splitter are set to
\begin{equation}
    \ket{\Psi}_\text{In}^{\text{GHZ}}=\ket{++--},
\end{equation}
which corresponds to photons in the diagonal polarisation state $\ket{+}=1/\sqrt{2}\left( \ket{H}+\ket{V}\right)$ in inputs 1 and 2 and $\ket{-}=1/\sqrt{2}\left( \ket{H}-\ket{V}\right)$ in inputs 3 and 4. $\ket{H}$ and $\ket{V}$ denote horizontal and vertical polarisation states, respectively. By postselecting on one photon in each output mode, we generate the state
\begin{equation}\label{eq_ghz}
\ket{\Psi}_\text{out}^\text{GHZ}=\frac{1}{\sqrt{2}}\left(\ket{{+}{+}{-}{-}} - \ket{{-}{-}{+}{+}}\right),
\end{equation}
which is equivalent to the four-photon GHZ state under local unitary operations. The success probability of this scheme, i.e. the probability of measuring all photons in separate outputs, is $p_\text{succ} = 1/8$~\cite{Beige2005}.
To probe the quality of the generated state, we perform a full quantum state tomography~\cite{James2001} by projecting the four photons into all 81 combinations of X-, Y- and Z-basis measurements. 
From the detected output statistics, we reconstruct the density matrix of the generated state by performing a maximum likelihood estimation (MLE)~\cite{Hradil1997, Rehacek2001, Rehacek2007}. 

From the reconstructed density matrix $\rho_\text{exp}$ we determine the fidelity to the ideal output state ${\ket{\Psi_\text{ideal}}}$ as ${F=\bra{\Psi_\text{ideal}}\rho_\text{exp}\ket{\Psi_\text{ideal}}}$, and the purity as ${P=\operatorname{Tr}\left(\rho_\mathrm{exp}^2\right)}$.
The fidelity obtained from the reconstructed density matrix shown in Figure~\ref{fig:ghz_W_results} a) to the ideal GHZ state is $F_\text{GHZ}=0.947\pm0.009$, surpassing the biseparability threshold of 0.5 for GHZ states~\cite{GUHNE2009}. The purity of the reconstructed state is $P_\text{GHZ}=0.911\pm0.017$.

In total, 5914 postselected four-photon events were measured at an average rate of \SI{0.122}{\per\second}. Statistical uncertainties were obtained by resampling the raw photon counts with a Poissonian distribution 200 times and performing a full MLE for each sample.

\subsection{Four-photon W state}
Rotating the polarisation of one input photon sends the state
\begin{equation}
    \ket{\Psi}_\text{In}^\text{W}=\ket{+---}
\end{equation}
to the 4×4 multiport splitter.
By again postselecting on one photon in each output mode, we are left with the state~\cite{Beige2005}
\begin{equation}
   \ket{\Psi}_\text{out}^\text{W} = \frac{1}{2}\left(\ket{{+}{-}{-}{-}} + \ket{{-}{+}{-}{-}}-\ket{{-}{-}{+}{-}}-\ket{{-}{-}{-}{+}}\right),
\end{equation}
which is locally equivalent to the four-photon W state. The success probability of generating the W state in this scheme is $p_\text{succ}=1/16$~\cite{Beige2005}. We again perform a full quantum state tomography together with an MLE to reconstruct the density matrix of the generated state. The reconstructed density matrix is shown in Figure~\ref{fig:ghz_W_results} b). We determine a fidelity to the ideal W state of $F_\text{W}=0.837\pm0.010$, exceeding the biseparability bound for the W-state fidelity of 0.75~\cite{GUHNE2009} and demonstrating genuine four-photon entanglement. The purity of the reconstructed state is $P_\text{W}=0.738\pm0.016$. 

In total, 9242 postselected four-photon events were measured at an average rate of \SI{0.070}{\per\second} over three consecutive measurement runs.

We thus demonstrate the reconfigurability of the entanglement generation scheme, as it is possible to generate different classes of multi-photon entangled states by preparing different single-photon polarisation states in the input.

\subsection{Heralding two-photon Bell states}
While postselected entanglement generation is sufficient for the implementation of many quantum communication protocols such as conference key agreement~\cite{murta2020,Pickston2023, ruckle2023}, quantum computation schemes that process the generated states further require the heralded generation of entanglement~\cite{Browne2005, Bartolucci2023, Knill2001, Barz2010, Wagenknecht2010}.
To address this, we show that our experimental setup is capable of generating heralded two-photon entangled states as proposed in~\cite{Bhatti_2025}.
For this, the input configuration $\ket{\Psi}_\text{In}^{\text{GHZ}}=\ket{++--}$ is used. By rewriting Eq.~(\ref{eq_ghz}) and expressing the outputs in the H/V basis with $\ket{\pm}=\frac{1}{\sqrt{2}}\left(\ket{H}\pm\ket{V}\right)$ we obtain
\begin{equation}
\begin{split}
\ket{\Psi}_\text{out}^{\text{GHZ}}
&= \frac{1}{\sqrt{2}}\Big(\ket{{+}{+}{-}{-}}_{1234} - \ket{{-}{-}{+}{+}}_{1234}\Big) \\
&= \frac{1}{2}\Big[\big(\ket{VV}-\ket{HH}\big)_{14}\ket{\Psi^-}_{23} \\
&\hphantom{{}= \frac{1}{2}\Big[}
 + \big(\ket{VH}-\ket{HV}\big)_{14}\ket{\Phi^-}_{23}\Big],
\end{split}
\end{equation}
which shows that the detection of $\ket{HH}_{14}$ or $\ket{VV}_{14}$ projects the photons in outputs 2 and 3 onto $\ket{\Psi^-}_{23}=\frac{1}{\sqrt{2}}\left(|HV\rangle_{23} - |VH\rangle_{23}\right)$, while $\ket{HV}_{14}$ or $\ket{VH}_{14}$ projects them onto $\ket{\Phi^-}_{23}=\frac{1}{\sqrt{2}}\left(|HH\rangle_{23} - |VV\rangle_{23}\right)$. 

\begin{figure}
    \centering
    \includegraphics[width=\linewidth]{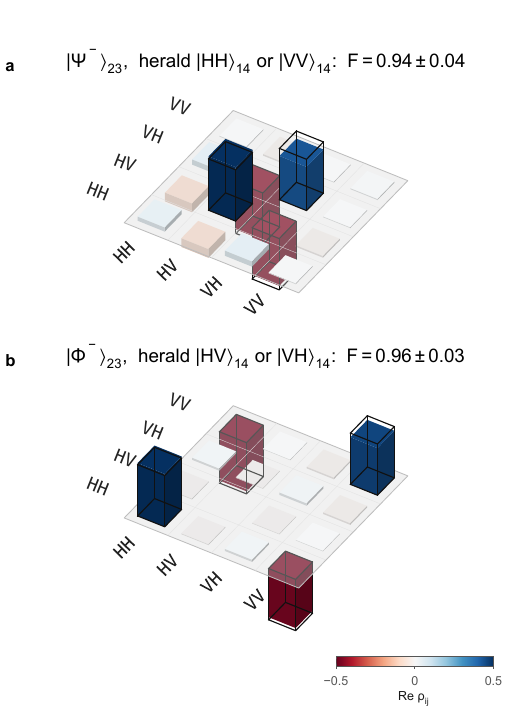}
    \caption{\textbf{Reconstructed density matrices of the heralded Bell states.} Real part of the reconstructed density matrix in outputs 2 and 3 conditioned on a) the detection of $\ket{HH}_{14}$ or $\ket{VV}_{14}$ as well as b) conditioned on the detection of $\ket{HV}_{14}$ or $\ket{VH}_{14}$. From the reconstructed density matrices fidelities of $F_{\Psi^-} = 0.94\pm0.04$ and $F_{\Phi^-} = 0.96\pm0.03$ are determined. The full density matrices are depicted in Supplementary Information B.}
    \label{fig_heraldedbell}
\end{figure}

To assess the quality of the heralded Bell-state generation protocol, the full output statistics of the GHZ state generation are used. We perform a full quantum state tomography on the photons in outputs 2 and 3, conditioned on the detection patterns in outputs 1 and 4. The reconstructed density matrices for both states $\ket{\Psi^-}$ and $\ket{\Phi^-}$ are shown in Figure~\ref{fig_heraldedbell}.
From the reconstructed density matrices, we obtain fidelities of $F_{\Psi^-} = 0.94\pm0.04$ and $F_{\Phi^-} = 0.96\pm0.03$, respectively. In total, 616 heralded two-photon events were extracted from the GHZ tomography, corresponding to all measurements in which outputs 1 and 4 projected into the Z basis. 
We thus demonstrate the conditional generation of high-fidelity entangled two-photon states, suitable for further processing.

\section{Discussion}
We report the reconfigurable generation of high-fidelity multi-photon entangled states using indistinguishable single photons from a telecom C-band QD together with a fibre-integrated 4×4 multiport splitter. We demonstrate the generation of postselected four-photon GHZ and W states with fidelities of $F_\text{GHZ} = 0.947\pm0.009$ and $F_\text{W} = 0.837\pm0.010$, which is, to our knowledge, the first demonstration of genuine four-photon entanglement from a QD emitting directly in the telecom C-band.
Furthermore, we show that our scheme can be used to generate different heralded Bell states with fidelities of $F_{\Psi^-} = 0.94\pm0.04$ and $F_{\Phi^-} = 0.96\pm0.03$ for $\ket{\Psi^-}$ and $\ket{\Phi^-}$, respectively. All states were generated with the same experimental setup, varying only the polarisation of photons in the input.  

We attribute the remaining infidelity mainly to partial distinguishability of the emitted photons ($V_\text{HOM}=0.910\pm0.010$). For the GHZ state, the fidelity is limited by pairwise two-photon indistinguishabilities, as the relevant interference relies on the pairs of photons with parallel polarisations.
The W state is more sensitive to partial distinguishability as its generation relies on the interference of three input photons in the same polarisation state $\ket{-}$, which is consistent with the lower fidelity achieved.

The four-photon rates of \SI{0.122}{\per\second} for the GHZ state input, which is also used for the Bell states, and \SI{0.070}{\per\second} for the W state are limited by the end-to-end setup efficiency, which is determined from the four-photon rates to be $\approx 1.5$\%, accounting for the success probabilities of the state generation. As the $N$-photon count rate scales with the $N$-th power of the full setup efficiency, an increase in efficiency would significantly improve the four-photon rates without compromising the fidelity. For example, doubling the end-to-end efficiency, e.g. by improving fibre coupling, would increase the four-photon rate by a factor of 16.

Our scheme can be extended to N×N multiport splitters and more than four photons to generate larger multi-photon GHZ states by postselection or heralding~\cite{Bhatti2023, Bhatti_2025}. Recently, optimised linear-optical circuits for heralded GHZ-state generation have been proposed~\cite{bartolucci2026}. As the success probability decreases with the number of photons, this requires bright single-photon sources. Here, QDs offer a key advantage over probabilistic photon sources as their deterministic emission allows brightness improvements without intrinsically affecting their single-photon properties. This experiment thus provides an intermediate step towards scalable multi-photon entanglement generation.

Our results demonstrate the viability of telecom QDs for the generation of entangled multi-photon states for near-term photonic quantum technologies, with fidelities previously only achievable using inherently probabilistic photon sources in the telecom C-band. This opens the door to multi-party networking protocols like quantum conference key agreement, secret sharing and quantum voting within existing fibre infrastructures using telecom C-band QDs.

\section{Data Availability}
The authors declare that the data supporting the findings of this study are available within the paper and its Supplementary Information. The raw data can be shared upon request.

%------------------------------------------------------------------------------------------------
\section{References}
\bibliography{QDbib_fixed}

\begin{thebibliography}{10}
\expandafter\ifx\csname url\endcsname\relax
  \def\url#1{\texttt{#1}}\fi
\expandafter\ifx\csname urlprefix\endcsname\relax\def\urlprefix{URL }\fi
\providecommand{\bibinfo}[2]{#2}
\providecommand{\eprint}[2][]{\url{#2}}

\bibitem{pan2012}
\bibinfo{author}{Pan, J.-W.} \emph{et~al.}
\newblock \bibinfo{title}{Multiphoton entanglement and interferometry}.
\newblock \emph{\bibinfo{journal}{Rev. Mod. Phys.}}
  \textbf{\bibinfo{volume}{84}}, \bibinfo{pages}{777--838}
  (\bibinfo{year}{2012}).

\bibitem{Kimble2008}
\bibinfo{author}{Kimble, H.~J.}
\newblock \bibinfo{title}{The quantum internet}.
\newblock \emph{\bibinfo{journal}{Nature}} \textbf{\bibinfo{volume}{453}},
  \bibinfo{pages}{1023--1030} (\bibinfo{year}{2008}).

\bibitem{Wehner2018}
\bibinfo{author}{Wehner, S.}, \bibinfo{author}{Elkouss, D.} \&
  \bibinfo{author}{Hanson, R.}
\newblock \bibinfo{title}{Quantum internet: A vision for the road ahead}.
\newblock \emph{\bibinfo{journal}{Science}} \textbf{\bibinfo{volume}{362}},
  \bibinfo{pages}{eaam9288} (\bibinfo{year}{2018}).

\bibitem{Silverstone2016}
\bibinfo{author}{Silverstone, J.~W.}, \bibinfo{author}{Bonneau, D.},
  \bibinfo{author}{O'Brien, J.~L.} \& \bibinfo{author}{Thompson, M.~G.}
\newblock \bibinfo{title}{Silicon quantum photonics}.
\newblock \emph{\bibinfo{journal}{IEEE J. Sel. Top. Quantum Electron.}}
  \textbf{\bibinfo{volume}{22}}, \bibinfo{pages}{390--402}
  (\bibinfo{year}{2016}).

\bibitem{Vajner2022}
\bibinfo{author}{Vajner, D.~A.}, \bibinfo{author}{Rickert, L.},
  \bibinfo{author}{Gao, T.}, \bibinfo{author}{Kaymazlar, K.} \&
  \bibinfo{author}{Heindel, T.}
\newblock \bibinfo{title}{Quantum communication using semiconductor quantum
  dots}.
\newblock \emph{\bibinfo{journal}{Adv. Quantum Technol.}}
  \textbf{\bibinfo{volume}{5}}, \bibinfo{pages}{2100116}
  (\bibinfo{year}{2022}).

\bibitem{PsiQuantum_team2025}
\bibinfo{author}{{PsiQuantum team}}.
\newblock \bibinfo{title}{A manufacturable platform for photonic quantum
  computing}.
\newblock \emph{\bibinfo{journal}{Nature}} \textbf{\bibinfo{volume}{641}},
  \bibinfo{pages}{876--883} (\bibinfo{year}{2025}).

\bibitem{Proietti2021}
\bibinfo{author}{Proietti, M.} \emph{et~al.}
\newblock \bibinfo{title}{Experimental quantum conference key agreement}.
\newblock \emph{\bibinfo{journal}{Sci. Adv.}} \textbf{\bibinfo{volume}{7}},
  \bibinfo{pages}{eabe0395} (\bibinfo{year}{2021}).

\bibitem{Pickston2023}
\bibinfo{author}{Pickston, A.} \emph{et~al.}
\newblock \bibinfo{title}{Conference key agreement in a quantum network}.
\newblock \emph{\bibinfo{journal}{npj Quantum Inf.}}
  \textbf{\bibinfo{volume}{9}}, \bibinfo{pages}{82} (\bibinfo{year}{2023}).

\bibitem{murta2020}
\bibinfo{author}{Murta, G.}, \bibinfo{author}{Grasselli, F.},
  \bibinfo{author}{Kampermann, H.} \& \bibinfo{author}{Bruß, D.}
\newblock \bibinfo{title}{Quantum conference key agreement: A review}.
\newblock \emph{\bibinfo{journal}{Adv. Quantum Technol.}}
  \textbf{\bibinfo{volume}{3}}, \bibinfo{pages}{2000025}
  (\bibinfo{year}{2020}).

\bibitem{Hillery1999}
\bibinfo{author}{Hillery, M.}, \bibinfo{author}{Bu{\ifmmode \check{z}\else
  \v{z}\fi{}}ek, V.} \& \bibinfo{author}{Berthiaume, A.}
\newblock \bibinfo{title}{Quantum secret sharing}.
\newblock \emph{\bibinfo{journal}{Phys. Rev. A}} \textbf{\bibinfo{volume}{59}},
  \bibinfo{pages}{1829--1834} (\bibinfo{year}{1999}).

\bibitem{Pont2024}
\bibinfo{author}{Pont, M.} \emph{et~al.}
\newblock \bibinfo{title}{High-fidelity four-photon {GHZ} states on chip}.
\newblock \emph{\bibinfo{journal}{npj Quantum Inf.}}
  \textbf{\bibinfo{volume}{10}}, \bibinfo{pages}{50} (\bibinfo{year}{2024}).

\bibitem{Webb24}
\bibinfo{author}{Webb, J.~W.} \emph{et~al.}
\newblock \bibinfo{title}{Experimental anonymous quantum conferencing}.
\newblock \emph{\bibinfo{journal}{Optica}} \textbf{\bibinfo{volume}{11}},
  \bibinfo{pages}{872--875} (\bibinfo{year}{2024}).

\bibitem{ruckle2023}
\bibinfo{author}{R{\"u}ckle, L.} \emph{et~al.}
\newblock \bibinfo{title}{Experimental anonymous conference key agreement using
  linear cluster states}.
\newblock \emph{\bibinfo{journal}{Phys. Rev. Res.}}
  \textbf{\bibinfo{volume}{5}}, \bibinfo{pages}{033222} (\bibinfo{year}{2023}).

\bibitem{Thalacker2021}
\bibinfo{author}{Thalacker, C.}, \bibinfo{author}{Hahn, F.},
  \bibinfo{author}{de~Jong, J.}, \bibinfo{author}{Pappa, A.} \&
  \bibinfo{author}{Barz, S.}
\newblock \bibinfo{title}{Anonymous and secret communication in quantum
  networks}.
\newblock \emph{\bibinfo{journal}{New J. Phys.}} \textbf{\bibinfo{volume}{23}},
  \bibinfo{pages}{083026} (\bibinfo{year}{2021}).

\bibitem{Ho2026}
\bibinfo{author}{Ho, J.} \emph{et~al.}
\newblock \bibinfo{title}{Quantum-private distributed sensing}.
\newblock \emph{\bibinfo{journal}{J. Phys. Photonics}}
  \textbf{\bibinfo{volume}{8}}, \bibinfo{pages}{025006} (\bibinfo{year}{2026}).

\bibitem{Marcellino2026}
\bibinfo{author}{Marcellino, F.~J.}, \bibinfo{author}{Wu, M.} \&
  \bibinfo{author}{Thew, R.}
\newblock \bibinfo{title}{Experimental quantum voting using photonic
  {Greenberger-Horne-Zeilinger} states}.
\newblock \emph{\bibinfo{journal}{Phys. Rev. Lett.}}
  \textbf{\bibinfo{volume}{137}}, \bibinfo{pages}{060802}
  (\bibinfo{year}{2026}).

\bibitem{LaurentPuig2026}
\bibinfo{author}{Laurent-Puig, N.}, \bibinfo{author}{Baroni, M.},
  \bibinfo{author}{Centrone, F.} \& \bibinfo{author}{Diamanti, E.}
\newblock \bibinfo{title}{Experimental quantum electronic voting}.
\newblock \emph{\bibinfo{journal}{Phys. Rev. Lett.}}
  \textbf{\bibinfo{volume}{137}}, \bibinfo{pages}{060803}
  (\bibinfo{year}{2026}).

\bibitem{Tsujimoto2018}
\bibinfo{author}{Tsujimoto, Y.} \emph{et~al.}
\newblock \bibinfo{title}{High-fidelity entanglement swapping and generation of
  three-qubit {GHZ} state using asynchronous telecom photon pair sources}.
\newblock \emph{\bibinfo{journal}{Sci. Rep.}} \textbf{\bibinfo{volume}{8}},
  \bibinfo{pages}{1446} (\bibinfo{year}{2018}).

\bibitem{dosSantosMartins2025}
\bibinfo{author}{dos Santos~Martins, L.}, \bibinfo{author}{Laurent-Puig, N.},
  \bibinfo{author}{Lefebvre, P.}, \bibinfo{author}{Neves, S.} \&
  \bibinfo{author}{Diamanti, E.}
\newblock \bibinfo{title}{Realizing a compact, high-fidelity,
  telecom-wavelength source of multipartite entangled photons}.
\newblock \emph{\bibinfo{journal}{Opt. Express}} \textbf{\bibinfo{volume}{33}},
  \bibinfo{pages}{53468--53482} (\bibinfo{year}{2025}).

\bibitem{Kumar_2023}
\bibinfo{author}{Kumar, S.}, \bibinfo{author}{Bhatti, D.},
  \bibinfo{author}{Jones, A.~E.} \& \bibinfo{author}{Barz, S.}
\newblock \bibinfo{title}{Experimental entanglement generation using multiport
  beam splitters}.
\newblock \emph{\bibinfo{journal}{New J. Phys.}} \textbf{\bibinfo{volume}{25}},
  \bibinfo{pages}{063027} (\bibinfo{year}{2023}).

\bibitem{wang2016}
\bibinfo{author}{Wang, X.-L.} \emph{et~al.}
\newblock \bibinfo{title}{Experimental ten-photon entanglement}.
\newblock \emph{\bibinfo{journal}{Phys. Rev. Lett.}}
  \textbf{\bibinfo{volume}{117}}, \bibinfo{pages}{210502}
  (\bibinfo{year}{2016}).

\bibitem{Somaschi2016}
\bibinfo{author}{Somaschi, N.} \emph{et~al.}
\newblock \bibinfo{title}{Near-optimal single-photon sources in the solid
  state}.
\newblock \emph{\bibinfo{journal}{Nat. Photonics}}
  \textbf{\bibinfo{volume}{10}}, \bibinfo{pages}{340--345}
  (\bibinfo{year}{2016}).

\bibitem{Ding2016}
\bibinfo{author}{Ding, X.} \emph{et~al.}
\newblock \bibinfo{title}{On-demand single photons with high extraction
  efficiency and near-unity indistinguishability from a resonantly driven
  quantum dot in a micropillar}.
\newblock \emph{\bibinfo{journal}{Phys. Rev. Lett.}}
  \textbf{\bibinfo{volume}{116}}, \bibinfo{pages}{020401}
  (\bibinfo{year}{2016}).

\bibitem{Tomm2021}
\bibinfo{author}{Tomm, N.} \emph{et~al.}
\newblock \bibinfo{title}{A bright and fast source of coherent single photons}.
\newblock \emph{\bibinfo{journal}{Nat. Nanotechnol.}}
  \textbf{\bibinfo{volume}{16}}, \bibinfo{pages}{399--403}
  (\bibinfo{year}{2021}).

\bibitem{Akopian2006}
\bibinfo{author}{Akopian, N.} \emph{et~al.}
\newblock \bibinfo{title}{Entangled photon pairs from semiconductor quantum
  dots}.
\newblock \emph{\bibinfo{journal}{Phys. Rev. Lett.}}
  \textbf{\bibinfo{volume}{96}}, \bibinfo{pages}{130501}
  (\bibinfo{year}{2006}).

\bibitem{wang2019}
\bibinfo{author}{Wang, H.} \emph{et~al.}
\newblock \bibinfo{title}{On-demand semiconductor source of entangled photons
  which simultaneously has high fidelity, efficiency, and
  indistinguishability}.
\newblock \emph{\bibinfo{journal}{Phys. Rev. Lett.}}
  \textbf{\bibinfo{volume}{122}}, \bibinfo{pages}{113602}
  (\bibinfo{year}{2019}).

\bibitem{Huber2018}
\bibinfo{author}{Huber, D.} \emph{et~al.}
\newblock \bibinfo{title}{Strain-tunable {GaAs} quantum dot: A nearly
  dephasing-free source of entangled photon pairs on demand}.
\newblock \emph{\bibinfo{journal}{Phys. Rev. Lett.}}
  \textbf{\bibinfo{volume}{121}}, \bibinfo{pages}{033902}
  (\bibinfo{year}{2018}).

\bibitem{Schwartz2016}
\bibinfo{author}{Schwartz, I.} \emph{et~al.}
\newblock \bibinfo{title}{Deterministic generation of a cluster state of
  entangled photons}.
\newblock \emph{\bibinfo{journal}{Science}} \textbf{\bibinfo{volume}{354}},
  \bibinfo{pages}{434--437} (\bibinfo{year}{2016}).

\bibitem{Cogan2023}
\bibinfo{author}{Cogan, D.}, \bibinfo{author}{Su, Z.-E.},
  \bibinfo{author}{Kenneth, O.} \& \bibinfo{author}{Gershoni, D.}
\newblock \bibinfo{title}{Deterministic generation of indistinguishable photons
  in a cluster state}.
\newblock \emph{\bibinfo{journal}{Nat. Photonics}}
  \textbf{\bibinfo{volume}{17}}, \bibinfo{pages}{324--329}
  (\bibinfo{year}{2023}).

\bibitem{liu2019}
\bibinfo{author}{Liu, J.} \emph{et~al.}
\newblock \bibinfo{title}{A solid-state source of strongly entangled photon
  pairs with high brightness and indistinguishability}.
\newblock \emph{\bibinfo{journal}{Nat. Nanotechnol.}}
  \textbf{\bibinfo{volume}{14}}, \bibinfo{pages}{586--593}
  (\bibinfo{year}{2019}).

\bibitem{Istrati2020}
\bibinfo{author}{Istrati, D.} \emph{et~al.}
\newblock \bibinfo{title}{Sequential generation of linear cluster states from a
  single photon emitter}.
\newblock \emph{\bibinfo{journal}{Nat. Commun.}} \textbf{\bibinfo{volume}{11}},
  \bibinfo{pages}{5501} (\bibinfo{year}{2020}).

\bibitem{Li2020}
\bibinfo{author}{Li, J.-P.} \emph{et~al.}
\newblock \bibinfo{title}{Multiphoton graph states from a solid-state
  single-photon source}.
\newblock \emph{\bibinfo{journal}{ACS Photonics}} \textbf{\bibinfo{volume}{7}},
  \bibinfo{pages}{1603--1610} (\bibinfo{year}{2020}).

\bibitem{Cao2024}
\bibinfo{author}{Cao, H.} \emph{et~al.}
\newblock \bibinfo{title}{Photonic source of heralded
  {Greenberger}-{Horne}-{Zeilinger} states}.
\newblock \emph{\bibinfo{journal}{Phys. Rev. Lett.}}
  \textbf{\bibinfo{volume}{132}}, \bibinfo{pages}{130604}
  (\bibinfo{year}{2024}).

\bibitem{Maring2024}
\bibinfo{author}{Maring, N.} \emph{et~al.}
\newblock \bibinfo{title}{A versatile single-photon-based quantum computing
  platform}.
\newblock \emph{\bibinfo{journal}{Nat. Photonics}}
  \textbf{\bibinfo{volume}{18}}, \bibinfo{pages}{603--609}
  (\bibinfo{year}{2024}).

\bibitem{Zaske2012}
\bibinfo{author}{Zaske, S.} \emph{et~al.}
\newblock \bibinfo{title}{Visible-to-telecom quantum frequency conversion of
  light from a single quantum emitter}.
\newblock \emph{\bibinfo{journal}{Phys. Rev. Lett.}}
  \textbf{\bibinfo{volume}{109}}, \bibinfo{pages}{147404}
  (\bibinfo{year}{2012}).

\bibitem{DeGreve2012}
\bibinfo{author}{De~Greve, K.} \emph{et~al.}
\newblock \bibinfo{title}{Quantum-dot spin-photon entanglement via frequency
  downconversion to telecom wavelength}.
\newblock \emph{\bibinfo{journal}{Nature}} \textbf{\bibinfo{volume}{491}},
  \bibinfo{pages}{421--425} (\bibinfo{year}{2012}).

\bibitem{Morrison2021}
\bibinfo{author}{Morrison, C.~L.} \emph{et~al.}
\newblock \bibinfo{title}{A bright source of telecom single photons based on
  quantum frequency conversion}.
\newblock \emph{\bibinfo{journal}{Applied Physics Letters}}
  \textbf{\bibinfo{volume}{118}}, \bibinfo{pages}{174003}
  (\bibinfo{year}{2021}).

\bibitem{chen2024}
\bibinfo{author}{Chen, S.} \emph{et~al.}
\newblock \bibinfo{title}{Heralded three-photon entanglement from a
  single-photon source on a photonic chip}.
\newblock \emph{\bibinfo{journal}{Phys. Rev. Lett.}}
  \textbf{\bibinfo{volume}{132}}, \bibinfo{pages}{130603}
  (\bibinfo{year}{2024}).

\bibitem{cohen2026}
\bibinfo{author}{Cohen, M.} \emph{et~al.}
\newblock \bibinfo{title}{Compact and efficient quantum frequency conversion of
  a fiber-pigtailed single-photon source}.
\newblock \emph{\bibinfo{journal}{APL Quantum}} \textbf{\bibinfo{volume}{3}},
  \bibinfo{pages}{016101} (\bibinfo{year}{2026}).

\bibitem{Strassmann19}
\bibinfo{author}{Strassmann, P.~C.}, \bibinfo{author}{Martin, A.},
  \bibinfo{author}{Gisin, N.} \& \bibinfo{author}{Afzelius, M.}
\newblock \bibinfo{title}{Spectral noise in frequency conversion from the
  visible to the telecommunication {C}-band}.
\newblock \emph{\bibinfo{journal}{Opt. Express}} \textbf{\bibinfo{volume}{27}},
  \bibinfo{pages}{14298--14307} (\bibinfo{year}{2019}).

\bibitem{Nawrath2021}
\bibinfo{author}{Nawrath, C.} \emph{et~al.}
\newblock \bibinfo{title}{Resonance fluorescence of single {In(Ga)As} quantum
  dots emitting in the telecom {C}-band}.
\newblock \emph{\bibinfo{journal}{Appl. Phys. Lett.}}
  \textbf{\bibinfo{volume}{118}}, \bibinfo{pages}{244002}
  (\bibinfo{year}{2021}).

\bibitem{nawrath2023}
\bibinfo{author}{Nawrath, C.} \emph{et~al.}
\newblock \bibinfo{title}{Bright source of {Purcell}-enhanced, triggered,
  single photons in the telecom {C}-band}.
\newblock \emph{\bibinfo{journal}{Adv. Quantum Technol.}}
  \textbf{\bibinfo{volume}{6}}, \bibinfo{pages}{2300111}
  (\bibinfo{year}{2023}).

\bibitem{Anderson2020}
\bibinfo{author}{Anderson, M.} \emph{et~al.}
\newblock \bibinfo{title}{Quantum teleportation using highly coherent emission
  from telecom {C}-band quantum dots}.
\newblock \emph{\bibinfo{journal}{npj Quantum Inf.}}
  \textbf{\bibinfo{volume}{6}}, \bibinfo{pages}{14} (\bibinfo{year}{2020}).

\bibitem{Kaupp_CBand_emitter}
\bibinfo{author}{Kaupp, J.} \emph{et~al.}
\newblock \bibinfo{title}{{Purcell}-enhanced single-photon emission in the
  telecom {C}-band}.
\newblock \emph{\bibinfo{journal}{Adv. Quantum Technol.}}
  \textbf{\bibinfo{volume}{6}}, \bibinfo{pages}{2300242}
  (\bibinfo{year}{2023}).

\bibitem{Holewa2024}
\bibinfo{author}{Holewa, P.} \emph{et~al.}
\newblock \bibinfo{title}{High-throughput quantum photonic devices emitting
  indistinguishable photons in the telecom {C}-band}.
\newblock \emph{\bibinfo{journal}{Nat. Commun.}} \textbf{\bibinfo{volume}{15}},
  \bibinfo{pages}{3358} (\bibinfo{year}{2024}).

\bibitem{kim2025twophotoninterferenceinasquantum}
\bibinfo{author}{Kim, J.} \emph{et~al.}
\newblock \bibinfo{title}{Two-photon interference from an {InAs} quantum dot
  emitting in the telecom {C}-band}.
\newblock \emph{\bibinfo{journal}{Adv. Quantum Technol.}}
  \textbf{\bibinfo{volume}{8}}, \bibinfo{pages}{e2500069}
  (\bibinfo{year}{2025}).

\bibitem{Hauser2026}
\bibinfo{author}{Hauser, N.} \emph{et~al.}
\newblock \bibinfo{title}{Deterministic and highly indistinguishable single
  photons in the telecom {C}-band}.
\newblock \emph{\bibinfo{journal}{Nat. Commun.}} \textbf{\bibinfo{volume}{17}},
  \bibinfo{pages}{537} (\bibinfo{year}{2026}).

\bibitem{Muller2018}
\bibinfo{author}{M{\"{u}}ller, T.} \emph{et~al.}
\newblock \bibinfo{title}{A quantum light-emitting diode for the standard
  telecom window around 1,550 nm}.
\newblock \emph{\bibinfo{journal}{Nat. Commun.}} \textbf{\bibinfo{volume}{9}},
  \bibinfo{pages}{862} (\bibinfo{year}{2018}).

\bibitem{zeuner2021}
\bibinfo{author}{Zeuner, K.~D.} \emph{et~al.}
\newblock \bibinfo{title}{On-demand generation of entangled photon pairs in the
  telecom {C}-band with {InAs} quantum dots}.
\newblock \emph{\bibinfo{journal}{ACS Photonics}} \textbf{\bibinfo{volume}{8}},
  \bibinfo{pages}{2337--2344} (\bibinfo{year}{2021}).

\bibitem{Lettner2021}
\bibinfo{author}{Lettner, T.} \emph{et~al.}
\newblock \bibinfo{title}{Strain-controlled quantum dot fine structure for
  entangled photon generation at 1550~nm}.
\newblock \emph{\bibinfo{journal}{Nano Lett.}} \textbf{\bibinfo{volume}{21}},
  \bibinfo{pages}{10501--10506} (\bibinfo{year}{2021}).

\bibitem{musial2025}
\bibinfo{author}{Musiał, A.} \emph{et~al.}
\newblock \bibinfo{title}{Generation of {C}-band entangled photon pairs by
  biexciton-exciton cascade from symmetric {InAs/InP} quantum dots}
  (\bibinfo{year}{2025}).
\newblock \bibinfo{note}{Preprint at https://arxiv.org/abs/2509.24500}.

\bibitem{joos2026_entanglement}
\bibinfo{author}{Joos, R.} \emph{et~al.}
\newblock \bibinfo{title}{Telecom {C}-band source of triggered
  polarization-entangled photon pairs combining high coincidence rates,
  fidelities and single-photon purity}.
\newblock \emph{\bibinfo{journal}{Advanced Quantum Technologies}}
  \textbf{\bibinfo{volume}{9}}, \bibinfo{pages}{e70317} (\bibinfo{year}{2026}).

\bibitem{joos2026}
\bibinfo{author}{Joos, R.} \emph{et~al.}
\newblock \bibinfo{title}{Quantum teleportation with photons from remote
  quantum dots emitting at telecom {C}-band} (\bibinfo{year}{2026}).
\newblock \bibinfo{note}{Preprint at https://arxiv.org/abs/2611.19954}.

\bibitem{Laccotripes2024_ncom}
\bibinfo{author}{Laccotripes, P.} \emph{et~al.}
\newblock \bibinfo{title}{Spin-photon entanglement with direct photon emission
  in the telecom {C}-band}.
\newblock \emph{\bibinfo{journal}{Nat. Commun.}} \textbf{\bibinfo{volume}{15}},
  \bibinfo{pages}{9740} (\bibinfo{year}{2024}).

\bibitem{laccotripes2025}
\bibinfo{author}{Laccotripes, P.} \emph{et~al.}
\newblock \bibinfo{title}{An entangled photon source for the telecom {C}-band
  based on a semiconductor-confined spin} (\bibinfo{year}{2025}).
\newblock \bibinfo{note}{Preprint at https://arxiv.org/abs/2507.01648}.

\bibitem{peniakov2026}
\bibinfo{author}{Peniakov, G.} \emph{et~al.}
\newblock \bibinfo{title}{Photonic cluster state generation from a quantum dot
  emitting in the telecom {C}-band} (\bibinfo{year}{2026}).
\newblock \bibinfo{note}{Preprint at https://arxiv.org/abs/2607.04896}.

\bibitem{Michl2026}
\bibinfo{author}{Michl, J.~M.} \emph{et~al.}
\newblock \bibinfo{title}{A spin-photon interface in the telecom {C}-band with
  long hole spin dephasing time}.
\newblock \emph{\bibinfo{journal}{Nat. Commun.}} \textbf{\bibinfo{volume}{17}},
  \bibinfo{pages}{10458} (\bibinfo{year}{2026}).

\bibitem{Beige2005}
\bibinfo{author}{Lim, Y.~L.} \& \bibinfo{author}{Beige, A.}
\newblock \bibinfo{title}{Multiphoton entanglement through a {Bell}-multiport
  beam splitter}.
\newblock \emph{\bibinfo{journal}{Phys. Rev. A}} \textbf{\bibinfo{volume}{71}},
  \bibinfo{pages}{062311} (\bibinfo{year}{2005}).

\bibitem{Bhatti_2025}
\bibinfo{author}{Bhatti, D.} \& \bibinfo{author}{Barz, S.}
\newblock \bibinfo{title}{Heralding higher-dimensional {Bell} and
  {Greenberger}–{Horne}–{Zeilinger} states using multiport splitters}.
\newblock \emph{\bibinfo{journal}{New J. Phys.}} \textbf{\bibinfo{volume}{27}},
  \bibinfo{pages}{033006} (\bibinfo{year}{2025}).

\bibitem{Zhang2016}
\bibinfo{author}{Zhang, C.} \emph{et~al.}
\newblock \bibinfo{title}{Generation and applications of an ultrahigh-fidelity
  four-photon {Greenberger}-{Horne}-{Zeilinger} state}.
\newblock \emph{\bibinfo{journal}{Opt. Express}} \textbf{\bibinfo{volume}{24}},
  \bibinfo{pages}{27059--27069} (\bibinfo{year}{2016}).

\bibitem{Muenzberg2022}
\bibinfo{author}{Münzberg, J.} \emph{et~al.}
\newblock \bibinfo{title}{Fast and efficient demultiplexing of single photons
  from a quantum dot with resonantly enhanced electro-optic modulators}.
\newblock \emph{\bibinfo{journal}{APL Photonics}} \textbf{\bibinfo{volume}{7}},
  \bibinfo{pages}{070802} (\bibinfo{year}{2022}).

\bibitem{James2001}
\bibinfo{author}{James, D. F.~V.}, \bibinfo{author}{Kwiat, P.~G.},
  \bibinfo{author}{Munro, W.~J.} \& \bibinfo{author}{White, A.~G.}
\newblock \bibinfo{title}{Measurement of qubits}.
\newblock \emph{\bibinfo{journal}{Phys. Rev. A}} \textbf{\bibinfo{volume}{64}},
  \bibinfo{pages}{052312} (\bibinfo{year}{2001}).

\bibitem{Hradil1997}
\bibinfo{author}{Hradil, Z.}
\newblock \bibinfo{title}{Quantum-state estimation}.
\newblock \emph{\bibinfo{journal}{Phys. Rev. A}} \textbf{\bibinfo{volume}{55}},
  \bibinfo{pages}{R1561--R1564} (\bibinfo{year}{1997}).

\bibitem{Rehacek2001}
\bibinfo{author}{{\ifmmode \check{R}\else \v{R}\fi{}}eh{\'a}{\ifmmode
  \check{c}\else \v{c}\fi{}}ek, J.}, \bibinfo{author}{Hradil, Z.} \&
  \bibinfo{author}{Je{\ifmmode \check{z}\else \v{z}\fi{}}ek, M.}
\newblock \bibinfo{title}{Iterative algorithm for reconstruction of entangled
  states}.
\newblock \emph{\bibinfo{journal}{Phys. Rev. A}} \textbf{\bibinfo{volume}{63}},
  \bibinfo{pages}{040303(R)} (\bibinfo{year}{2001}).

\bibitem{Rehacek2007}
\bibinfo{author}{{\ifmmode \check{R}\else \v{R}\fi{}}eh{\'a}{\ifmmode
  \check{c}\else \v{c}\fi{}}ek, J.}, \bibinfo{author}{Hradil, Z.},
  \bibinfo{author}{Knill, E.} \& \bibinfo{author}{Lvovsky, A.~I.}
\newblock \bibinfo{title}{Diluted maximum-likelihood algorithm for quantum
  tomography}.
\newblock \emph{\bibinfo{journal}{Phys. Rev. A}} \textbf{\bibinfo{volume}{75}},
  \bibinfo{pages}{042108} (\bibinfo{year}{2007}).

\bibitem{GUHNE2009}
\bibinfo{author}{Gühne, O.} \& \bibinfo{author}{Tóth, G.}
\newblock \bibinfo{title}{Entanglement detection}.
\newblock \emph{\bibinfo{journal}{Phys. Rep.}} \textbf{\bibinfo{volume}{474}},
  \bibinfo{pages}{1--75} (\bibinfo{year}{2009}).

\bibitem{Browne2005}
\bibinfo{author}{Browne, D.~E.} \& \bibinfo{author}{Rudolph, T.}
\newblock \bibinfo{title}{Resource-efficient linear optical quantum
  computation}.
\newblock \emph{\bibinfo{journal}{Phys. Rev. Lett.}}
  \textbf{\bibinfo{volume}{95}}, \bibinfo{pages}{010501}
  (\bibinfo{year}{2005}).

\bibitem{Bartolucci2023}
\bibinfo{author}{Bartolucci, S.} \emph{et~al.}
\newblock \bibinfo{title}{Fusion-based quantum computation}.
\newblock \emph{\bibinfo{journal}{Nat. Commun.}} \textbf{\bibinfo{volume}{14}},
  \bibinfo{pages}{912} (\bibinfo{year}{2023}).

\bibitem{Knill2001}
\bibinfo{author}{Knill, E.}, \bibinfo{author}{Laflamme, R.} \&
  \bibinfo{author}{Milburn, G.~J.}
\newblock \bibinfo{title}{A scheme for efficient quantum computation with
  linear optics}.
\newblock \emph{\bibinfo{journal}{Nature}} \textbf{\bibinfo{volume}{409}},
  \bibinfo{pages}{46--52} (\bibinfo{year}{2001}).

\bibitem{Barz2010}
\bibinfo{author}{Barz, S.}, \bibinfo{author}{Cronenberg, G.},
  \bibinfo{author}{Zeilinger, A.} \& \bibinfo{author}{Walther, P.}
\newblock \bibinfo{title}{Heralded generation of entangled photon pairs}.
\newblock \emph{\bibinfo{journal}{Nat. Photonics}}
  \textbf{\bibinfo{volume}{4}}, \bibinfo{pages}{553--556}
  (\bibinfo{year}{2010}).

\bibitem{Wagenknecht2010}
\bibinfo{author}{Wagenknecht, C.} \emph{et~al.}
\newblock \bibinfo{title}{Experimental demonstration of a heralded entanglement
  source}.
\newblock \emph{\bibinfo{journal}{Nat. Photonics}}
  \textbf{\bibinfo{volume}{4}}, \bibinfo{pages}{549--552}
  (\bibinfo{year}{2010}).

\bibitem{Bhatti2023}
\bibinfo{author}{Bhatti, D.} \& \bibinfo{author}{Barz, S.}
\newblock \bibinfo{title}{Generating {G}reenberger-{H}orne-{Z}eilinger states
  using multiport splitters}.
\newblock \emph{\bibinfo{journal}{Phys. Rev. A}}
  \textbf{\bibinfo{volume}{107}}, \bibinfo{pages}{033714}
  (\bibinfo{year}{2023}).

\bibitem{bartolucci2026}
\bibinfo{author}{Bartolucci, S.} \emph{et~al.}
\newblock \bibinfo{title}{Beyond fidelity: Resolving errors in photonic seed
  state generation} (\bibinfo{year}{2026}).
\newblock \bibinfo{note}{Preprint at https://arxiv.org/abs/2610.26603}.

\bibitem{Wilbur2022}
\bibinfo{author}{Wilbur, G.~R.} \emph{et~al.}
\newblock \bibinfo{title}{Notch-filtered adiabatic rapid passage for optically
  driven quantum light sources}.
\newblock \emph{\bibinfo{journal}{APL Photonics}} \textbf{\bibinfo{volume}{7}},
  \bibinfo{pages}{111302} (\bibinfo{year}{2022}).

\bibitem{Koong2021}
\bibinfo{author}{Koong, Z.~X.} \emph{et~al.}
\newblock \bibinfo{title}{Coherent dynamics in quantum emitters under
  dichromatic excitation}.
\newblock \emph{\bibinfo{journal}{Phys. Rev. Lett.}}
  \textbf{\bibinfo{volume}{126}}, \bibinfo{pages}{047403}
  (\bibinfo{year}{2021}).

\bibitem{He2019}
\bibinfo{author}{He, Y.-M.} \emph{et~al.}
\newblock \bibinfo{title}{Coherently driving a single quantum two-level system
  with dichromatic laser pulses}.
\newblock \emph{\bibinfo{journal}{Nat. Phys.}} \textbf{\bibinfo{volume}{15}},
  \bibinfo{pages}{941--946} (\bibinfo{year}{2019}).

\end{thebibliography}
\clearpage
\section{Acknowledgements}
We thank M. Bayerbach, S. Kumar and J. Huster for helpful discussions, J. Heinze for help in setting up the 4f pulse shaper and S. D'Aurelio for support with the measurement software.

We acknowledge support from the Federal Ministry of Research, Technology and Space (BMFTR, projects SiSiQ: FKZ 01N14920, PhotonQ: FKZ 01N121124A, QR.N: FKZ 16KIS2207, TD.QR: FKZ 16KISS026, QCyber: 16KIS2590K), and the Deutsche Forschungsgemeinschaft (DFG, German Research Foundation, 431314977/GRK2642, 516238647/SFB 1667, 563437379/SPP2514), the Centre for Integrated Quantum Science and Technology (IQST), the Ministry of Science, Research and Arts Baden-Württemberg via the IQST Graduate School @QuantumBW.
Furthermore, we would like to acknowledge support from the state of Bavaria and the Federal Ministry of Research, Technology and Space (BMFTR, projects PhotonQ: FKZ 01N121124B, QuNET+ICLink: FKZ 16KIS1975).

%------------------------------------------------------------------------------------------------

\section{Competing interests}
The authors declare no competing interests.

\clearpage
\newpage
\onecolumngrid
\section{Supplementary Information}
\renewcommand{\thefigure}{A\arabic{figure}}
\setcounter{figure}{0}

\subsection{A) QD single-photon source}\label{app:source}
\begin{figure}[h!]
    \centering
    \includegraphics[width=1\linewidth]{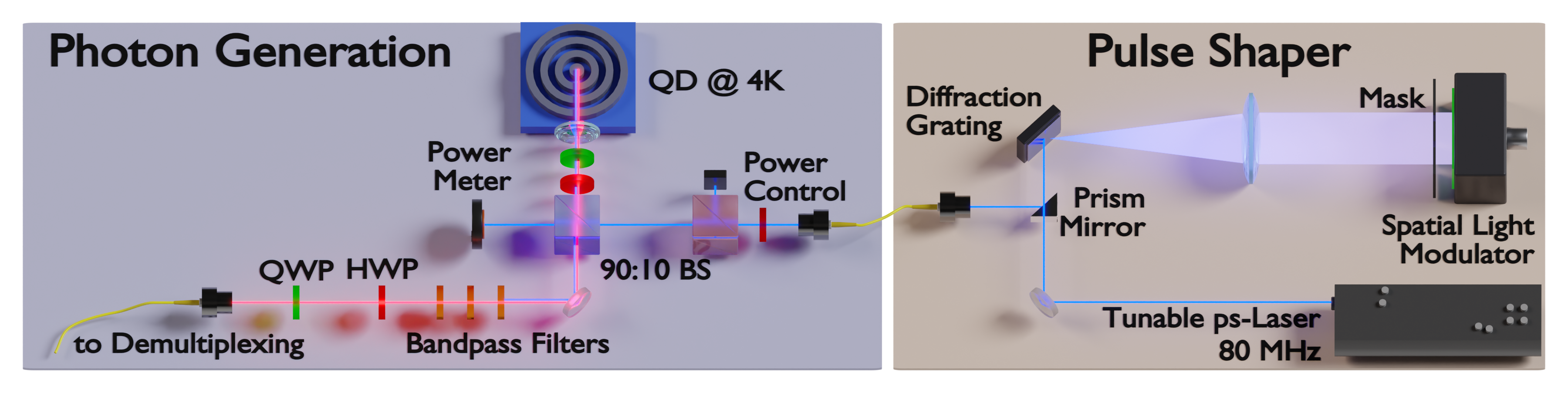}
    \caption{\textbf{QD setup for single-photon generation.} An InAs/InAlGaAs quantum dot integrated into a CBG resonator within a \SI{4}{K} cryostat is optically excited using a tunable ps-laser with \SI{80} {MHz} repetition rate. The laser is spectrally and temporally shaped using a spatial-light-modulator (SLM)-based 4f pulse shaper and sent to the QD using a 90:10 beam splitter (BS). The emission is spectrally filtered using multiple bandpass filters.}
    \label{fig:appendixsetup}
\end{figure}

\begin{figure}
    \centering
    \includegraphics[width=0.9\linewidth]{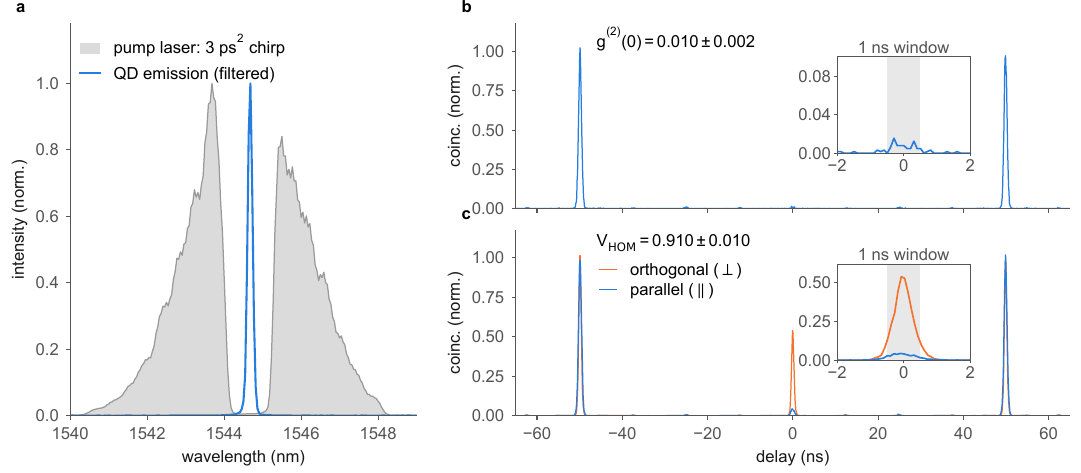}
    \caption{\textbf{Characterisation of QD excitation and emission.} a) Spectrum of the excitation laser and filtered QD emission. Excitation scheme inspired by~\cite{Wilbur2022, Koong2021, He2019}. b) Second-order autocorrelation measurement. $g^{(2)}(\tau=0)=0.010\pm0.002$ is observed. c) Two-photon interference measurement. A two-photon indistinguishability of $V_\text{HOM}=0.910\pm0.010$ is measured.}
    \label{fig:qdexcitation}
\end{figure}

The single-photon source used in this experiment is an InAs/InAlGaAs QD in a circular Bragg grating (CBG) resonator inside a \SI{4}{K} cryostat. The device has previously been introduced and characterised in~\cite{kim2025twophotoninterferenceinasquantum} and~\cite{Hauser2026}, where two-photon indistinguishabilities of $V_\text{HOM} > 90\%$ have been shown using longitudinal acoustic (LA) phonon-assisted excitation at low pump powers. Here, we optically excite the QD using spectrally and temporally shaped picosecond laser pulses to generate indistinguishable single photons. The experimental setup with a 4f pulse shaper is depicted in Figure~\ref{fig:appendixsetup}. The pulses are shaped following a chirped dichromatic excitation scheme with a spectral hole at the QD emission wavelength~\cite{Wilbur2022, Koong2021, He2019}. The spectra of the excitation laser and filtered QD emission are shown in Figure~\ref{fig:qdexcitation} a). We set a chirp of \SI{3}{ps}$^2$ on the excitation laser.

The operating point in terms of pump spectrum, chirp, and pump power is optimised empirically for two-photon indistinguishability. We measure a low multi-photon probability with $g^{(2)}(\tau=0)=0.010\pm0.002$ and a two-photon indistinguishability of $V_\text{HOM}=0.910\pm0.010$, as depicted in Figure~\ref{fig:qdexcitation} b) and c).
Correlation data is analysed in a \SI{1}{ns} window around $\tau=0$, which corresponds to the coincidence window used in the experiment.

\clearpage

\subsection{B) Full density matrices for GHZ, W and Bell states}
\begin{figure}[h!]
    \centering
    \includegraphics[width=1\linewidth]{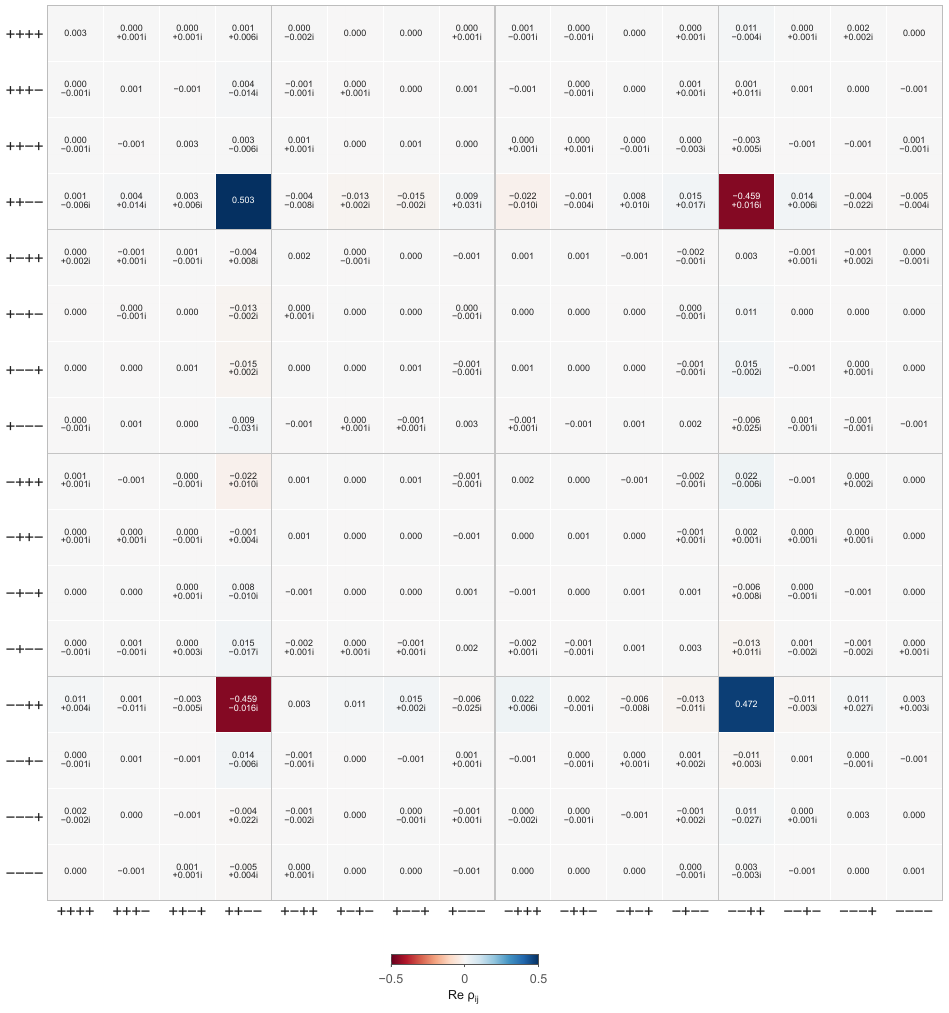}
    \caption{\textbf{Full reconstructed density matrix for the GHZ state.} All complex matrix elements shown. Imaginary values < 0.001 are omitted.}
    \label{supfig_GHZ}
\end{figure}

\begin{figure}
    \centering
    \includegraphics[width=1\linewidth]{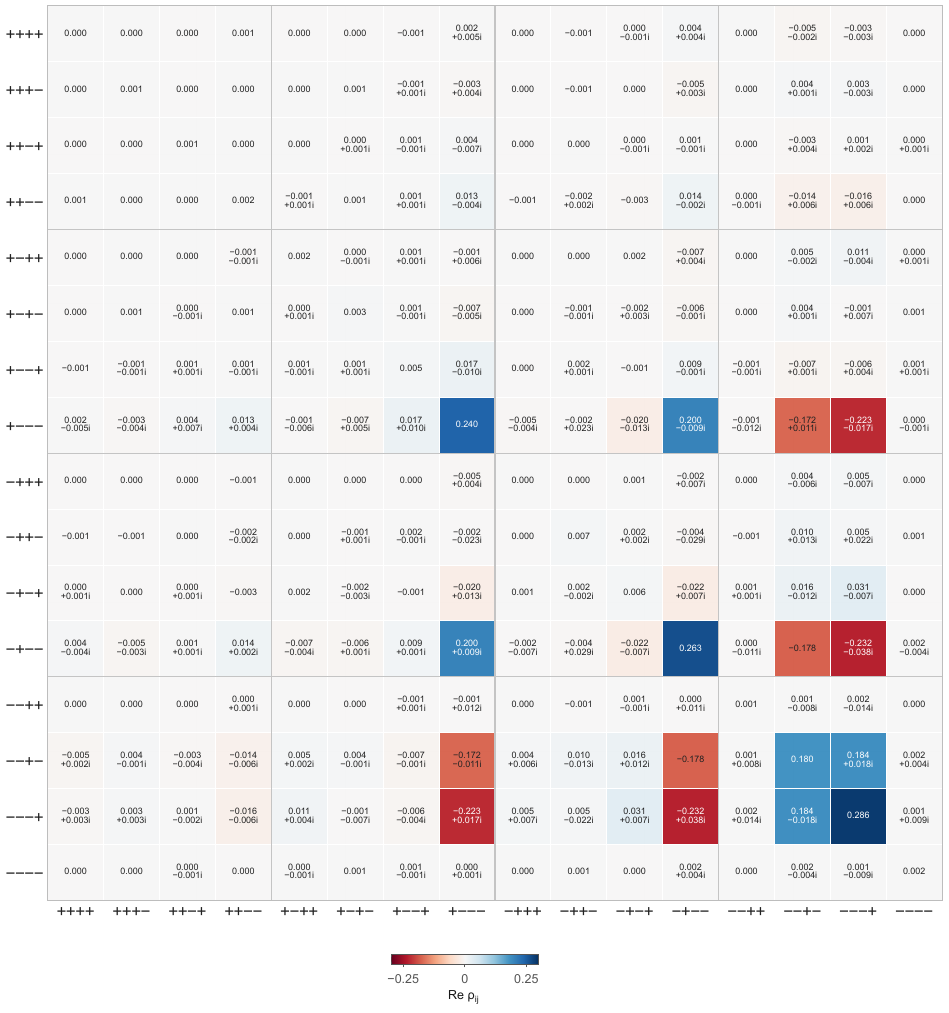}
    \caption{\textbf{Full reconstructed density matrix for the W state.} All complex matrix elements shown. Imaginary values < 0.001 are omitted.}
    \label{supfig_W}
\end{figure}

\begin{figure}
    \centering
    \includegraphics[width=0.8\linewidth]{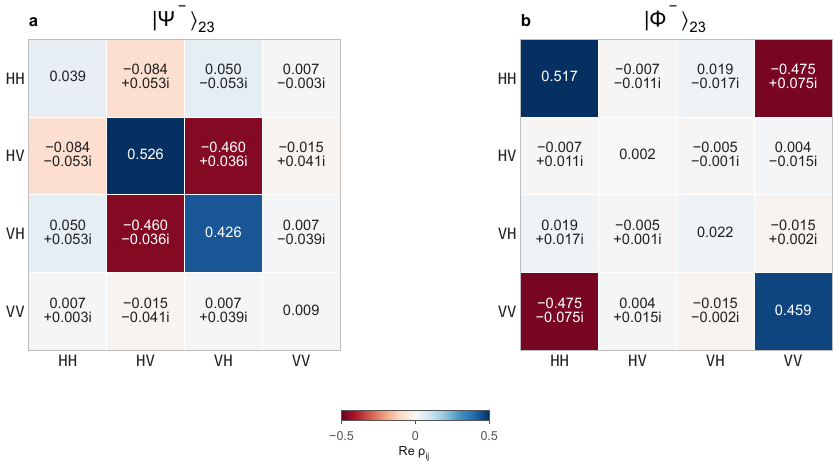}
    \caption{\textbf{Full reconstructed density matrix for the heralded Bell states.} All complex matrix elements shown. Imaginary values < 0.001 are omitted.}
    \label{supfig_Bell}
\end{figure}

The full reconstructed density matrices with all matrix elements for the GHZ, W and Bell states are shown in Figures~\ref{supfig_GHZ},~\ref{supfig_W} and~\ref{supfig_Bell}, respectively.

\end{document}